\documentclass[12pt]{article}
\usepackage[T1]{fontenc}
\usepackage{amsmath,amssymb,amsthm}
\usepackage[margin=1in]{geometry}
\usepackage{hyperref}
\usepackage{color}
\usepackage[affil-it]{authblk}
\usepackage{subcaption}
\usepackage{mathrsfs} 
\usepackage{slashed} 
\usepackage{graphicx}
\usepackage{booktabs} 
\usepackage{dcolumn}
\usepackage{bm}

\usepackage{amsmath}
\usepackage{float}
\usepackage{xcolor}

\title{ The Stern-Gerlach experiment and Intraparticle Entanglement in a free electron }

\author{P. Dasgupta \and D. Gangopadhyay }

\affil{ Department of Physics, Sister Nivedita University, DG Block , Newtown, Action Area 1, 
	
	Kolkata 700156, India }

\begin{document}

\maketitle
\begin{abstract}
     The Dirac wavefunctions are used to re-analyse the Stern-Gerlach experiment. These wave functions already incorporate the intraparticle entanglement between spin and momentum degrees of freedom for all non-zero momenta. We show analytically  that this entanglement  results in the observation that the screen spot intensities of the $+1/2$ and $-1/2$ spins are never equal.This observation was recorded by the protagonists hundred years ago. But the reason for this discrepancy was not understood. Equivalent statements are true for a positron beam.
\end{abstract}

Interparticle entanglement refers to quantum correlations between two or more spatially separated particles each having  a single degree of freedom \cite{b.1,b.2,b.3,b.4,b.5,b.11b,b.12,b.14,b.15,b.22,b.23,b.24,b.30,b.31,b.42,Sudarshan1}. Here the composite wavefunction cannot be written as a direct product of the wavefunctions of the subsystems. Entanglement can also arise between two different degrees of freedom of the same particle. Here also the wavefunction of the particle cannot be written as a direct product of wavefunctions corresponding to the individual degrees of freedom. This is {\it intra-particle entanglement}. Recently it was shown that the Dirac wavefunctions for the electron (positron) already incorporates this possibility for all non-zero momenta  \cite{PDGintra}. Relevant previous literature are in \cite{Harshman2006, Sudarshan,DunninghamPalgeVedral2009,Azzini20}.
Experimental verifications have been reported in \cite{Almeida2008,Gadway2009}. These experiments used external interactions to induce entanglement between momentum and spin of a single particle.
In this context, Zurek first explained the Stern-Gerlach (S.G) experiment \cite{Stern-Ger,Pointer} arguing that the unitary evolution
suffices to establish  non-separability
although starting from an initial separable state \cite{vonNeumann}. The inhomogeneous magnetic field induces entanglement between the spin and translation degrees of freedom of a single electron. Zurek's arguments were as follows. 
For the hamiltonian 
\begin{equation}
    H=\frac{\widehat{p}^2}{2m}+V+\mu\widehat{\sigma}_3\widehat{p}
\end{equation}
 $\mu \widehat{\sigma}_3\widehat{p}$ is the perturbing interaction induced by the apparatus (oriented along Z-axis) with interaction strength $\mu<<1$.
The time evolution operator is
$U(t)=\sum_{i=0}^1 |i_s\rangle e^{-\frac{i\mu \widehat{p}\lambda_it}{\hbar}}\langle i_s|$.
For an initially separable state $|\chi\rangle\rangle=\sum_i \alpha_i |i_s\rangle\otimes |\beta\rangle$ where $|\beta\rangle$ is continuous and $|\chi\rangle\rangle$ denotes a ket  as direct product of discreet $|i\rangle$ and continuous ket $|\beta\rangle$. On projecting on position basis along Z-axis we get $|\chi\rangle=\langle z|\chi\rangle\rangle=\sum_{i=0}^1\alpha_i|i\rangle\otimes \beta(z)$. Here $|\chi\rangle$ only consists of discrete vectors $|i\rangle$.
The action of time evolution gives
\begin{equation}
    \begin{split}
        U(t)|\chi\rangle=\sum_{j=0}^1|j\rangle e^{-\frac{i\mu \widehat{p}\lambda_it}{\hbar}} \langle j| \big [\sum_{i=0}^1 \alpha_i|i\rangle \otimes \beta(z)\big]\\
        =e^{-\frac{i\mu \widehat{p}t}{\hbar}}\big [\alpha_0|0\rangle\otimes\beta(z)\big]+e^{\frac{i\mu \widehat{p}t}{\hbar}}\big [\alpha_1|1\rangle\otimes\beta(z)\big]\\
       = \alpha_0|0\rangle\otimes \beta(z+\mu t)+\alpha_1|1\rangle\otimes \beta(z-\mu t)
    \end{split}
\end{equation}
where $e^{-\frac{ix_0 \widehat{p}}{\hbar}}\beta(z)=\beta(z-z_0)$ and $z_0=\mu t$.
Thus, although initial state was separable at time $t=0$ the final state after time $t$ is unseparable  because of the interaction potential.  The spin up electron gets translated by an amount $+\mu t$ and the probability of it hitting the screen at $z=+\mu t$ is $|\alpha_0|^2$. Similarly the spin down electron  gets translated by $-\mu t$ with probability of it hitting the screen at $z=-\mu t$ being $|\alpha_1|^2$. If $\alpha_0=\alpha_1=\frac{1}{\sqrt{2}}$ then the probability of getting $P(0)=P(1)=\frac{1}{2}$.

\begin{figure}[H]
    \centering
    \includegraphics[width=1\linewidth]{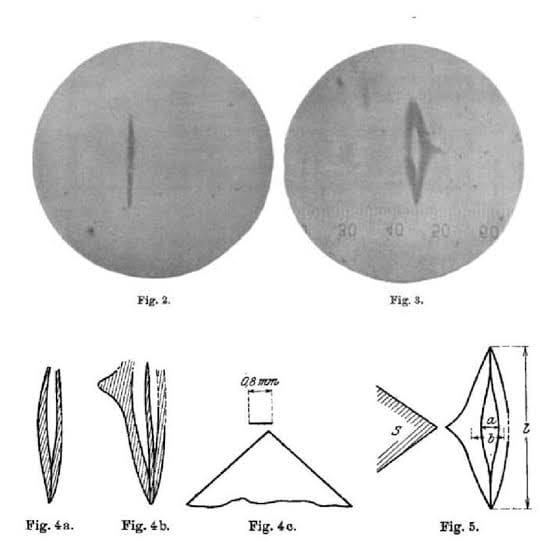}
   \caption{Stern-Gerlach Plates (Courtesy: \cite{Stern-Ger}) showing thicker spin up band in comparison to spin down band}
     \label{sgp_or}
\end{figure}

However, the spot intensities of the $\pm{1/2}$ spins are never equal. This was first noted by Bohr and Mott, \cite{Stern-Ger,Bohr1928,Mott1929}.  Fig. \ref{sgp_or} is a reproduction of the original experimental results and it is clearly seen that the intensities of the spin recording patches are unequal.

In this work we show that  whereas the external potential induced by the inhomogeneous magnetic field separates the spin $\pm\frac{1}{2}$ regions \cite{Stern-Ger,Pointer} , the inherent intraparticle entanglement between spin and momentum degrees of freedom results in  the intensities of the two ($\pm 1/2$) spin patches {\it being always unequal}.

Recall that in \cite{PDG} it was shown that in interparticle entanglement for spatially separated maximally entangled bipartite qubits (Bell states) a SU(2) algebra exists under certain redefinitions. Subsequently the same authors used {\it Dirac solutions of the electron wavefunctions} \cite{PDGintra} to demonstrate {\it intraparticle} entanglement between spin and momentum degrees of freedom in case of a free electron. For all  non-zero momentum the spin and momentum degrees of freedom are always entangled. However, there can be no maximal {\it intra-particle entanglement} in Dirac spinors for non-zero momentum. They also showed the existence of  a closed algebra with momentum dependent structure functions.

Briefly recall \cite{PDGintra} as follows:
Plane wave solutions for positive and negative energies are $ \psi_+(x)=e^{-i\mathbf{p.x}}u(p)$ and $ \psi_-(x)=e^{i\mathbf{p.x}}v(p)$ respectively.
The positive energy spinors (electron) with momentum magnitude $p$  ( $p^2=p_x^2+p_y^2+p_z^2$) are:
\begin{equation}
\small
\label{e_spinors}
\begin{split}
|u(p,+1/2)\rangle = N_+
\begin{pmatrix}
1 \\ 0 \\ \frac{p_z}{E_{\mathbf{p}} + m} \\ \frac{p_x + i p_y}{E_{\mathbf{p}} + m}
\end{pmatrix};
|u(p,-1/2) \rangle= N_+
\begin{pmatrix}
0 \\ 1 \\ \frac{p_x - i p_y}{E_{\mathbf{p}} + m} \\ -\frac{p_z}{E_{\mathbf{p}} + m}
\end{pmatrix}
\end{split}
\end{equation} with $N_+= \sqrt{\frac{E_{\mathbf{p}} + m}{2E_p}}$,  and $E_p=+\sqrt{p^2+m^2}$.
Negative energy spinors (positron) with momentum  $p$ are:
\begin{equation}
\small
\label{p_spinors}
\begin{split}
|v(p, -1/2)\rangle = N_-
\begin{pmatrix}
 \frac{p_z}{E_{\mathbf{p}} - m} \\ \frac{p_x + i p_y}{E_{\mathbf{p}} - m}\\1 \\ 0 
\end{pmatrix};
|v(p, +1/2)\rangle = N_-
\begin{pmatrix}
 \frac{p_x - i p_y}{E_{\mathbf{p}} - m} \\ -\frac{p_z}{E_{\mathbf{p}} - m}\\0 \\1
\end{pmatrix}
\end{split}
\end{equation}
with $N_-=\sqrt{\frac{E_{\mathbf{p}} - m}{2E_p}}$ , $E_p=-\sqrt{p^2+m^2}$. 

Consider a free electron  (positron) with spin along $z$-axis and momentum $p$ with components $p_x$, $p_y$ and $p_z$. We introduce the following  notations. States without tilde correspond to electrons, with tilde means positrons. Electron states with $p=0$ and  $p>0$ are  $ |0_p\rangle=\begin{pmatrix}
            1\\0
        \end{pmatrix}_p$ and $|p\rangle=\begin{pmatrix}
            0\\p
        \end{pmatrix}=[p\begin{pmatrix}
            0\\1
        \end{pmatrix}]_p=p\begin{pmatrix}
            0\\1
        \end{pmatrix}_p=p|1_p\rangle$  respectively and $|1_p\rangle=\begin{pmatrix}
            0\\1
        \end{pmatrix}_p$. The up and down spins of an electron are  $|0_s\rangle=\begin{pmatrix}
            1\\0
        \end{pmatrix}_s \text{ and } |1_s\rangle=\begin{pmatrix}
            0\\1
        \end{pmatrix}_s$. Positron states with $p=0$ and $-p$ are $|\widetilde{1}_p\rangle=\widetilde{\begin{pmatrix}
            0\\1
        \end{pmatrix}_p}$ and $|-\widetilde{p}\rangle=[-p\widetilde{\begin{pmatrix}
            1\\0
        \end{pmatrix}]_p}=-p|\widetilde{1}_p\rangle$ respectively. The up spin and down spin of a positron is represented by $|\widetilde{1}_s\rangle=\widetilde{\begin{pmatrix}
            0\\1
        \end{pmatrix}_s}$ and $|\widetilde{0}_s\rangle=\widetilde{\begin{pmatrix}
 1\\0
\end{pmatrix}_s}$ respectively. Note that $p$ takes continuous values. 

In the rest frame 
($p=0$) the above Dirac spinor for electron with up and down spin are  $ |u(p=0, +1/2)\rangle =|0_p0_s\rangle $ and $|u(p=0, -1/2)\rangle = 
 |0_p1_s\rangle$ respectively. Similarly the up and down spin of positron in rest frame is represented by  $|v(p=0, -1/2)\rangle =|\widetilde{1_p}\widetilde{0_s}\rangle$ and $|v(p=0, +1/2)\rangle = 
|\widetilde{1_p}\widetilde{1_s}\rangle$ respectively. Note that we always measure spin along $z-$ axis and  we have used $|i_pj_s\rangle=|i_p\rangle|j_s\rangle$ for $(i,j=0,1).$

 In the rest frame there is only the spin degree of freedom and questions of intra-particle entanglement does not arise. Similar arguments hold for the positron solutions.

Rewrite   (\ref{e_spinors}) and (\ref{p_spinors}) in polar co-ordinates  $	p_x=p\sin\theta\cos\phi,\enskip p_y=p\sin\theta\sin\phi,\enskip p_z=p\cos\theta$ as follows :
\begin{equation}
\label{e_bell}
\begin{split}
|u(p,+\tfrac12)\rangle&=N\Big(|0_p0_s\rangle+\frac{p\cos\theta}{|E_p|+m}|1_p0_s\rangle+\frac{p\sin\theta\,e^{i\phi}}{|E_p|+m}|1_p1_s\rangle\Big)\\
|u(p,-\tfrac12)\rangle&=N\Big(|0_p1_s\rangle+\frac{p\sin\theta\,e^{-i\phi}}{|E_p|+m}|1_p0_s\rangle-\frac{p\cos\theta}{|E_p|+m}|1_p1_s\rangle\Big)
    \end{split}
\end{equation}
\begin{equation}
\label{p_bell}
\begin{split}
|v(p,-\tfrac12)\rangle&=N\Big(-\frac{p\cos\theta}{|E_p|+m}|\widetilde{0_p}\widetilde{0_s}\rangle-\frac{p\sin\theta\,e^{i\phi}}{|E_p|+m}|\widetilde{0_p}\widetilde{1_s}\rangle+|\widetilde{1_p}\widetilde{0_s}\rangle\Big)\\[4pt]
|v(p,+\tfrac12)\rangle&=N\Big(-\frac{p\sin\theta\,e^{-i\phi}}{|E_p|+m}|\widetilde{0_p}\widetilde{0_s}\rangle+\frac{p\cos\theta}{|E_p|+m}|\widetilde{0_p}\widetilde{1_s}\rangle+|\widetilde{1_p}\widetilde{1_s}\rangle\Big)
\end{split}
\end{equation}
where we have $ N=\sqrt{\frac{|E_p|+m}{2|E_p|}}$. 

The superposition of only electron states $|u(p,\pm 1/2)\rangle$ is 
\begin{equation}
\label{psi+}
\begin{split}
     |\psi(p)\rangle
=\frac{1}{\sqrt{2}}\left(|u(p,+\tfrac12)\rangle
+|u(p,-\tfrac12)\rangle\right)
\end{split}
\end{equation}
  The probabilities of finding the electron in $|i_s\rangle$ is given by $P(i_s)=|\langle i_s|\psi(p)\rangle|^2$ and the probability of finding it in the state $|j_p\rangle$ is $P(j_p)=|\langle j_p|\psi(p)\rangle|^2$ where $(i,j=0,1)$. These probabilities are given explicitly in Table \ref{tab:spin_momentum_polar}. 
  
  Similarly, the superposition of only positron states $|v(p,\pm \frac{1}{2})\rangle$ is
\begin{equation}
\label{psi_tilde}
\begin{split}
|\widetilde{\psi}(p)\rangle=\frac{1}{\sqrt{2}}\left(
|v(p,+\tfrac12)\rangle+|v(p,-\tfrac12)\rangle
\right)
\end{split}
\end{equation}
 The probabilities of finding the positron in $|\widetilde i_s\rangle$ is given by $P(\widetilde i_s)=|\langle \widetilde i_s|\widetilde{\psi}(p)\rangle|^2$ and the probability of finding it in the state $|\widetilde j_p\rangle$ is $P(\widetilde j_p)=|\langle \widetilde  j_p|\widetilde{\psi}(p)\rangle|^2$ where $(i,j=0,1)$. These probabilities are given explicitly in Table \ref{tab:spin_momentum_polar}.

\begin{table}[H]
\centering
\caption{Spin and momentum measurement probabilities and their
physical interpretations for electron and positron states.}
\label{tab:spin_momentum_polar}
\renewcommand{\arraystretch}{1.7}
\setlength{\tabcolsep}{3pt}
\scriptsize
\begin{tabular}{c c c c}
\toprule

\multicolumn{2}{c}{\textbf{Electron}~$|\psi(p)\rangle$}
&
\multicolumn{2}{c}{\textbf{Positron}$|\widetilde{\psi}(p)\rangle$}
\\
\cmidrule(lr){1-2}
\cmidrule(lr){3-4}

\textbf{Physical meaning}
&
\textbf{Probability}
&
\textbf{Physical meaning}
&
\textbf{Probability}
\\

\midrule
\multicolumn{4}{c}{\textbf{Spin measurement}}
\\
\midrule

$\uparrow$
&
$\displaystyle P(0_s)=|\langle 0_s|\psi(p)\rangle|^2=
\frac12+
\frac{p^2\sin\theta\cos\theta\cos\phi}
{2(|E_p|+m)}$
&
$\downarrow$
&
$\displaystyle P(\widetilde{0}_s)=\langle \widetilde 0_s|\widetilde{\psi}(p)\rangle|^2=
\frac12+
\frac{p^2\sin\theta\cos\theta\cos\phi}
{2|E_p|(|E_p|+m)}$
\\

$\downarrow$
&
$\displaystyle P(1_s)=\langle 1_s|\psi(p)\rangle|^2=
\frac12-
\frac{p^2\sin\theta\cos\theta\cos\phi}
{2|E_p|(|E_p|+m)}$
&
$\uparrow$
&
$\displaystyle P(\widetilde{1}_s)=\langle \widetilde{1}_s|\widetilde{\psi}(p)\rangle|^2=
\frac12-
\frac{p^2\sin\theta\cos\theta\cos\phi}
{2|E_p|(|E_p|+m)}$
\\

\midrule
\multicolumn{4}{c}{\textbf{Momentum measurement}}
\\
\midrule

&
$\displaystyle P(0_p)=|\langle 0_p|\psi(p)\rangle|^2\Big|_{p=0}=1$
&
&
$\displaystyle P(\widetilde{0}_p)=\langle \widetilde 0_p|\widetilde{\psi}(p)\rangle|^2=
\frac{p^2}{4}\Big[1+\frac{m}{\sqrt{p^2+m^2}}\Big]$
\\

&
$\displaystyle P(1_p)=\langle 1_p|\psi(p)\rangle|^2=
\frac{p^2}{4}\Big[1+\frac{m}{\sqrt{p^2+m^2}}\Big]$
&
&
$\displaystyle P(\widetilde{1}_p)=\langle \widetilde 1_p|\widetilde{\psi}(p)\rangle|^2\Big|_{p=0}=1$
\\

\bottomrule
\end{tabular}
\end{table}

Let us analyse the $p=0$ and $p\neq 0$ scenarios.

{({\it a})} ${\bf p=0:}$

The spin measurement outcomes are $P(0_s)=P(1_s)=\frac{1}{2}$ and $P(\widetilde{0}_s)=P(\widetilde{1}_s)=\frac{1}{2}$, i.e.,  the probability of finding an electron with spin up and spin down are equal. Similar argument holds for positron as well. The outcomes of the momentum measurements
$P(0_p)=P(\widetilde{1}_p)=1$ and $P(1_p)=P(\widetilde{0}_p)=0$
 indicates that the probability of finding the electron (or positron) in rest frame is unity. 

{({\it b}) ${\bf{p\neq 0}:}$

The spin measurement outcomes are $P(0_s)>P(1_s)$ and $P(\widetilde{0}_s)>P(\widetilde{1}_s)$
,i.e.,the probability of finding an electron with spin up is greater than probability of finding it with spin down. In case of a positron ,  the probability of finding it with spin down is greater than probability of finding it with spin up. The probability of finding the electron (or positron) with momentum magnitude $p$ is given by $P(1_p)=P(\widetilde{0}_p)=\frac{p^2}{4}[1+\frac{m}{\sqrt{p^2+m^2}}] \neq 0$ for any non-zero momentum.

The setup of Stern-Gerlach experiment showing the unequal intensities of spin up $P(0_s)$ and spin down $P(1_s)$ for electrons for $p\neq 0$ is given in Fig. \ref{intaSG}.  

The intensity of the recorded spin patches in the Stern- Gerlach experiment are obviously proportional to the relevant calculated  probabilities of the spins. {\it Thus, the observed unequal spin patches are immediately explained because we have to remember that the electrons are moving and hence the momentum $p\neq 0$. The entries in Table 1 thus explains the situation that perplexed Bohr and Mott hundred years ago!}
\begin{figure}[H]
    \centering
    \includegraphics[width=0.75\linewidth]{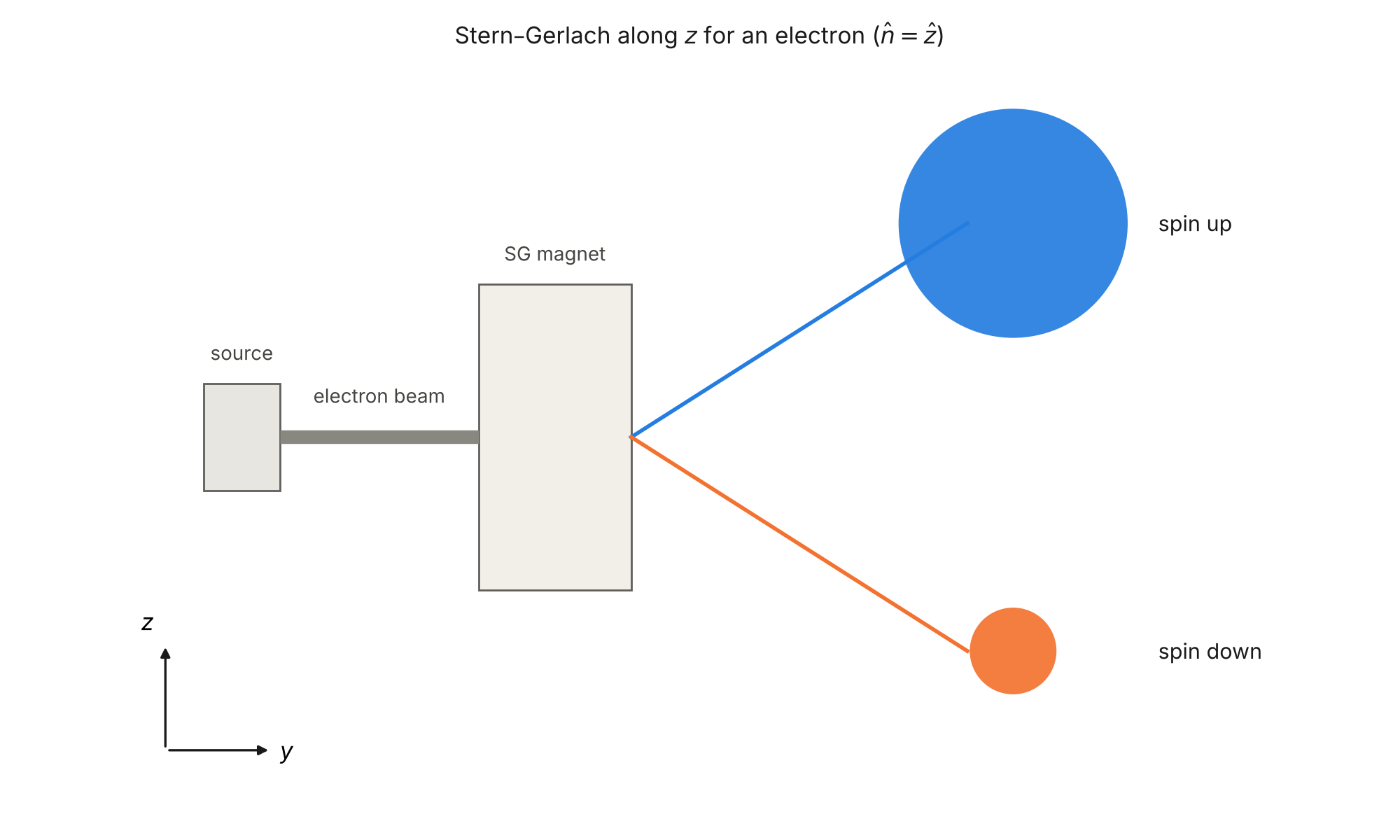}
   \caption{Experimental Setup and observed outcomes of Stern-Gerlach Experiment in presence of Intraparticle Entanglement ($p\neq0$) showing unequal intensities of spin up and spin down}
	\label{intaSG}
\end{figure}
For completeness and as a sequel we consider a superposition of all the four basis states as follows:
 \begin{equation}
 \label{Psi_e_e-}
\begin{aligned}
|\Psi\rangle{}&=
\frac12|u(p,+\tfrac12)\rangle
+\frac12|u(p,-\tfrac12)\rangle \oplus
\frac12|v(p,-\tfrac12)\rangle
+\frac12|v(p,+\tfrac12)\rangle\\[4pt]
={}&\frac{N}{2}\Bigg\{
\left[
|0_p0_s\rangle+|0_p1_s\rangle
\right.\left.
+\frac{p}{|E_p|+m}
\left(\cos\theta+\sin\theta e^{-i\phi}\right)
|1_p0_s\rangle
\right.\\
&\left.
+\frac{p}{|E_p|+m}
\left(\sin\theta e^{i\phi}-\cos\theta\right)
|1_p1_s\rangle
\right]\\ &\oplus
\left[
-\frac{p}{|E_p|+m}
\left(\cos\theta+\sin\theta e^{-i\phi}\right)
|\widetilde{0_p}\widetilde{0_s}\rangle
\right.\\
&\left.
+\frac{p}{|E_p|+m}
\left(\cos\theta-\sin\theta e^{i\phi}\right)
|\widetilde{0_p}\widetilde{1_s}\rangle
\right.\left.
+|\widetilde{1_p}\widetilde{0_s}\rangle
+|\widetilde{1_p}\widetilde{1_s}\rangle
\right]
\Bigg\}.
\end{aligned}
\end{equation}
where $\langle i_s|\widetilde{j}_s\rangle=\langle i_p|\widetilde{j}_p\rangle=0$.
The probabilities of finding the electron in state $|i_s\rangle$ is given by $P(i_s)=|\langle i_s|\Psi\rangle|^2$
and that of finding the positron in $|\widetilde i_s\rangle$ is given by $P(\widetilde i_s)=|\langle \widetilde i_s|{\Psi}\rangle|^2$.  The probability of finding  electron state $|j_p\rangle$ is $P(j_p)=|\langle j_p|\Psi\rangle|^2$ and of the positron is  $P(\widetilde{j}_p)=|\langle \widetilde{j}_p|\Psi\rangle|^2$ where $(i,j=0,1)$. These probabilities are exhaustively given in Table \ref{tab:spin_momentum_prob_comparison}. 

\begin{table}[H]
\centering
\caption{Spin and momentum measurement probabilities and their
physical interpretations for the electron and positron in the
combined state $|\Psi\rangle$.}
\label{tab:spin_momentum_prob_comparison}
\renewcommand{\arraystretch}{0.65}
\setlength{\tabcolsep}{1pt}
\scriptsize
\resizebox{\columnwidth}{!}{%
\begin{tabular}{c c c c}
\toprule

\multicolumn{2}{c}{\textbf{Electron}}
&
\multicolumn{2}{c}{\textbf{Positron}}
\\

\cmidrule(lr){1-2}
\cmidrule(lr){3-4}

\textbf{Physical meaning}
&
\textbf{Probability}
&
\textbf{Physical meaning}
&
\textbf{Probability}
\\

\midrule
\multicolumn{4}{c}{\textbf{Spin measurement}}
\\
\midrule

$\uparrow$
&
$\displaystyle
P(0_s)=
\frac{|E_p|+m}{8|E_p|}
\left[
1+\frac{p^2}{(|E_p|+m)^2}
(1+\sin 2\theta\cos\phi)
\right]$
&
$\downarrow$
&
$\displaystyle
P(\widetilde{0}_s)=
\frac{|E_p|+m}{8|E_p|}
\left[
1+\frac{p^2}{(|E_p|+m)^2}
(1+\sin 2\theta\cos\phi)
\right]$
\\

$\downarrow$
&
$\displaystyle
P(1_s)=
\frac{|E_p|+m}{8|E_p|}
\left[
1-\frac{p^2}{(|E_p|+m)^2}
(1-\sin 2\theta\cos\phi)
\right]$
&
$\uparrow$
&
$\displaystyle
P(\widetilde{1}_s)=
\frac{|E_p|+m}{8|E_p|}
\left[
1-\frac{p^2}{(|E_p|+m)^2}
(1-\sin 2\theta\cos\phi)
\right]$
\\

\midrule
\multicolumn{4}{c}{\textbf{Momentum measurement}}
\\
\midrule
&
$\displaystyle
P(0_p)=|\langle 0_p|\Psi\rangle|^2\Big|_{p=0}=1/2
$
&

&
$\displaystyle
P(\widetilde{0}_p)=|\langle \widetilde 0_p|\Psi\rangle|^2=
\frac{p^2}{8}\Big[1+\frac{m}{\sqrt{p^2+m^2}}\Big]
$
\\
&
$\displaystyle
P(1_p)=|\langle 1_p|\Psi\rangle|^2=
\frac{p^2}{8}\Big[1+\frac{m}{\sqrt{p^2+m^2}}\Big]
$
&

&
$\displaystyle
P(\widetilde{1}_p)=|\langle \widetilde 1_p|\Psi\rangle|^2\Big|_{p=0}=1/2
$
\\
\bottomrule
\end{tabular}%
}
\end{table}

The analysis of $p=0$ and $p\neq0$ scenarios gives us the following:

{({\it a})} ${\bf p=0:}$

The spin measurements yields $P(0_s)=P(\widetilde{0}_s)=\frac{1}{4}$ and $P(1_s)=P(\widetilde{1}_s)=\frac{1}{4}$ , {\it viz}, the intensities corresponding to electron with up spin and down spin are equal. Similarly the intensities corresponding to positron with spin up and down are also equal.  The outcomes of the momentum measurements are
$P(0_p)=P(\widetilde{1}_p)=1/2$ and $P(1_p)=P(\widetilde{0}_p)=0$.

{({\it b})} ${\bf p\neq0:}$

The spin measurements indicates $P(0_s)>P(1_s)$ and $P(\widetilde{0}_s)>P(\widetilde{1}_s)$ {\it ,viz,} the probability of finding an electron with spin up is greater than the probability of finding it with spin down, while for a positron  the probability of finding it with spin down is greater than the probability of finding it with spin up. Also note $P(0_s)=P(\widetilde{0}_s)$ and  $P(1_s)=P(\widetilde{1}_s)$ ,i.e. , the probability of finding and electron with spin up or down is equal to the probability of finding a positron with spin down or up respectively.
The probability of finding the electron (or positron) with momentum magnitude $p$ is given by $P(1_p)=P(\widetilde{0}_p)=\frac{p^2}{8}[1+\frac{m}{\sqrt{p^2+m^2}}] \neq 0$ for any non-zero momentum.
The entries in Table 2 again show that with this rather general superposition beam also the observed spin patch intensities for moving ($p\neq 0$) electrons and positrons will not be equal. 

Designning such an experiment will be difficult as the electrons and positrons will annihilate each other. But if through ingenious experimental design such an experiment is carried out , Table 2 contains the outcomes that has been  analytically and exactly calculated.

\section{Conclusion:}

We use the Dirac solutions for the wavefunctions of electrons and positrons to re-analyse the Stern-Gerlach experiment. These solutions already incorporate the intraparticle entanglement between spin and momentum degrees of freedom for all non-zero momenta. We prove  that this intraparticle entanglement  results in the observation that the screen spot intensities of the $+1/2$ and $-1/2$ spins are never equal.

\section{Acknowledgement}
One of the author(PDG) would like to thank Sister Nivedita University for providing research scholarship, under Student ID-2331207003001


\end{document}